\documentclass[12pt]{article}
\pdfoutput=1

\usepackage{amsmath,amssymb,amscd}
\usepackage{listings}
\usepackage{caption}
\usepackage{dsfont}
\usepackage{slashed}
\usepackage{color}

\usepackage[pdftex]{graphicx}
\usepackage{epstopdf}
\usepackage{subfigure}
\usepackage{epsfig}
\usepackage{listings}
\usepackage{caption}
\usepackage{cite}

\usepackage{multirow}

\newcommand{\bea}{\begin{align}}
\newcommand{\eea}{\end{align}}
\newcommand{\beq}{\begin{equation}}
\newcommand{\eeq}{\end{equation}}
\newcommand{\nbea}{\begin{align*}}
\newcommand{\neea}{\end{align*}}
\newcommand{\nbeq}{\begin{equation*}}
\newcommand{\neeq}{\end{equation*}}
\newcommand{\bear}{\begin{eqnarray}}  
\newcommand{\eear}{\end{eqnarray}}  

\numberwithin{equation}{section}
\begin{document}

\def\thefootnote{\fnsymbol{footnote}}

\begin{flushright}
{\tt KCL-PH-TH/2026-33, CERN-TH-2026-318}
\end{flushright}
%%%%%%%%%%%%%%%%%%%%%% F I G U R E %%%%%%%%%%%%%%%%%%%%%%%%%%%%%%%%%%%

\vspace{0.7cm}
\begin{center}
{\bf {\Large The Discovery of the Gluon}}
\end{center}

\medskip

\begin{center}{\large
{\bf John~Ellis}}
\end{center}

\begin{center}
{Theoretical Particle Physics and Cosmology Group, Department of
  Physics, King's~College~London, London WC2R 2LS, United Kingdom;\\
Theoretical Physics Division, CERN, CH-1211 Geneva 23,
  Switzerland}
  \end{center}

\vspace{0.7cm}

\centerline{\bf ABSTRACT}
\vspace{0.5cm}
One of the most important achievements at PETRA, the $e^+ e^-$ storage ring at DESY, was the discovery of the gluon via measurements of three-jet events. Here I present a personal recollection of this discovery, book-ended by a review of the background and a summary of subsequent developments.~~\\
\noindent  

~~\\
\begin{center}
\end{center}

\vspace{0.7cm}
\begin{flushleft}
December 2026
%Last modified by JE on \today
\end{flushleft}

\newpage

\section*{Foreword}

This year marks the 50th anniversaries of the PETRA storage ring and of the proposal to search for the gluon via three-jet events generated by hard gluon bremsstrahlung: $e^+ e^- \to q \bar q g$. I present here a personal perspective as an active contributor to the discovery of the gluon, and apologise for any sins of omission or commission. 
This paper is dedicated to the memory of my friends and collaborators Mary~K.~Gaillard and Graham~Ross, who are no longer with us. 

\section{Prehistory}

The advent in the early 1970s of $e^+ e^-$ colliders with centre-of-mass energies above 3~GeV (CEA in Cambridge USA, ADONE at Frascati and SPEAR at SLAC) stimulated theorists to think about the hadronic final states that might be produced.
Initially, it was widely expected that the cross-sections for $e^+ e^- \to$ exclusive hadronic final states would be suppressed relative to that for $e^+ e^- \to \mu^+ \mu^-$ by steeply-falling form factors. However, the observation of scaling in deep-inelastic scattering~\cite{DIS}, as predicted by the naive parton model, suggested that $R \equiv \sigma(e^+ e^- \to {\rm hadrons})/\sigma(e^+ e^- \to \mu^+ \mu^-)$ might be ${\cal O}(1)$. The minimal parton model with 3 colours of each of the $u, d$ and $s$ quarks suggested $R = 2$.

\section{The Discovery of 2-Jet Events}

The structure of the hadronic final state in $e^+ e^-$ collisions was  an early topic of discussion. Bjorken and Brodsky~\cite{Bjorken:1969wi} favoured a statistical model in which the final states would resemble the production of hadrons at low transverse momenta in hadron-hadron collisions. However, they also mentioned briefly the possibility that the final states might be jet-like. Two-jet structures were favoured by Cabibbo, Parisi and Testa~\cite{Cabibbo:1970mh} motivated by the parton model and by the observation at ADONE of a large cross-section for the production of pion pairs. They stated explicitly that they did not expect 3-jet final states in their model.

Following the stabilisation of $R$ at values $\sim 4$ above 4~GeV in the centre of mass, in 1975 the Mark I Collaboration at SPEAR published a study of hadronic final states aimed at comparing them with statistical and quark-parton-motivated 2-jet models, finding statistical evidence for a 2-jet structure at centre-of-mass energies of 6.2 and 7.4~GeV~\cite{Hanson:1975fe}.~\footnote{It should be noted, however, that the 2-jet structure was not clearly visible in individual events.} For each event they calculated the tensor
\begin{equation}
T^{\alpha \beta} \; \equiv \; \sum_k \left(\delta^{\alpha \beta} \mathbf{p_k}^2 - p_k^\alpha p_k^\beta \right) \, ,   
\end{equation}
which they diagonalised with eigenvalues $\lambda_1 > \lambda_2 > \lambda_3$, and defined a quantity called sphericity:
\begin{equation}
    S \; \equiv \; \frac{3 \lambda_3}{\lambda_1 + \lambda_2 + \lambda_3} \, .
\end{equation}
$S$ would approach unity for an isotropic phase-space distribution of particles, and 0 for a 2-jet event.

\begin{figure}[htb]
\begin{center}
%%%%%%%%%%%%%%%%%%%%%%%%%%%%%%%
\resizebox{7cm}{!}{\includegraphics{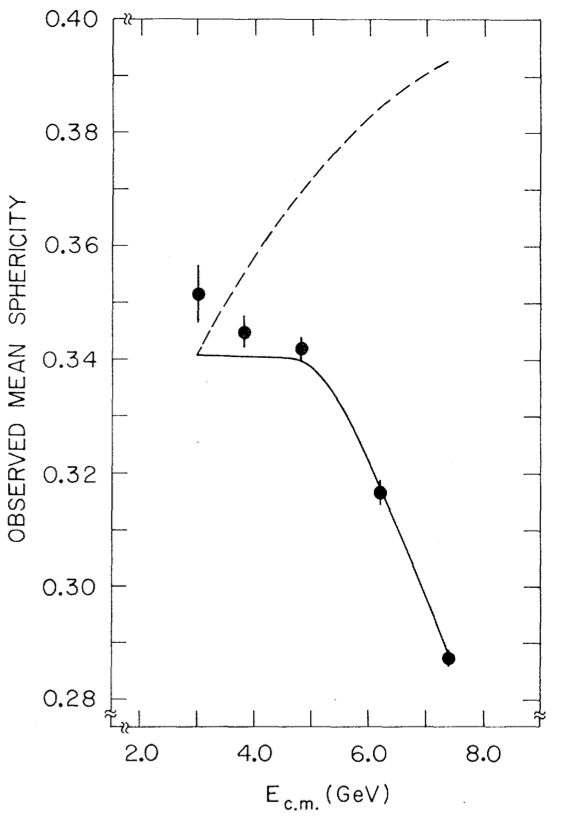}}
\end{center}
%\vspace{-3cm}
\caption{\it The mean values of sphericity measured at SPEAR at energies up to 7.4~GeV~\cite{Hanson:1975fe}.}
\label{fig:sphericity}
\end{figure}

Figure~\ref{fig:sphericity} shows the mean values of sphericity measured at several centre-of-mass energies. We see that the measurements do not distinguish between the 2-jet and isotropic phase-space models at energies $\lesssim 4$~GeV, but favour strongly the 2-jet model at the energies of 6.2 and 7.4~GeV. Moreover, the azimuthal angle distribution of the jet axes was well described by
\begin{equation}
\frac{d \sigma}{d \cos \theta} \; \propto \; \left(1 + (0.78 \pm 0.12) \cos^2 \theta \right) \, ,
\end{equation}
close to the prediction of the naive quark-parton model $\propto 1 + \cos^2 \theta$ when the quark masses could be neglected.

\section{Some Theoretical Background}

The qualitative successes of the naive quark-parton model raised questions about the underlying dynamics of the strong interactions. The scaling seen in deep-inelastic electron scattering~\cite{DIS} provided no evidence that partons interacted, but this contradicted basic features of quantum field theory. The general expectation of theorists was that partons should interact via the exchanges of some boson, which was called the ``gluon", following a paper written by Murray Gell-Mann in 1962~\cite{Gell-Mann:1962yej}, who used the word in a different sense. But what type of boson?

I started my PhD in the autumn of 1968, under the supervision of Bruno Renner, who had recently written together with Gell-Mann and Robert Oakes an influential paper on approximate chiral SU(3)$\times$SU(3) symmetry~\cite{Gell-Mann:1968hlm}. This is reflected in the relatively small masses of pseudoscalar mesons such as the pions, and in their pattern of interactions. Renner emphasised strongly to me the view that the gluon must be a spin-1 vector particle, as the exchanges of scalar gluons would introduce strong chiral symmetry breaking, whereas vector gluon interactions, being helicity-conserving, would preserve chiral symmetry. However, a second question then arose. Since colour SU(3) symmetry was generally accepted, there could be a singlet vector gluon with interactions described by an Abelian U(1) gauge theory, or an octet of vector gluons described by a non-Abelian SU(3) gauge theory of colour. According to Renner, the problem with the U(1) hypothesis was that the strong dynamics would be analogous to QED, which was manifestly not the case, whereas the problem with the SU(3) hypothesis was that nobody knew how to calculate in a non-Abelian gauge theory.

Were gluons real, or were they just a mnemonic for reproducing some properties of the unknown strong interaction dynamics? Back when he introduced quarks, Gell-Mann seemed ambivalent about their physical reality~\cite{Gell-Mann:1964ewy}. The first concrete evidence for their experimental reality came from the 1968 deep-inelastic electron scattering experiments that discovered (approximate) scaling as suggested by the parton model~\cite{DIS}, and the ratio of the longitudinal and transverse cross-sections, which indicated that the charged partons had spin 1/2.
The first indication that the proton might also contain neutral partons came from an analysis of the composition of the proton wave-function in the infinite-momentum frame by Chris Llewellyn Smith~\cite{CHLS}. This indicated that only about a half of the proton's momentum was carried by quarks  and antiquarks, and that the missing momentum must be carried by neutral constituents, most plausibly the conjectured gluons. Perhaps gluons were as real as quarks?

\section{Asymptotic Freedom}

Exact deep-inelastic scaling was anathema to theorists, who emphasised that any interactions of quarks in a quantum field theory would necessarily violate scaling. The success of the quark-parton model suggested that the interactions had to be relatively weak at short distances, whereas they clearly became strong at large distances, a property known as asymptotic freedom. No quantum field theories without non-Abelian gauge bosons were known to be asymptotically free. But what of theories with non-Abelian gauge symmetry?

The first indication that they might be asymptotically free had come in a 1965 paper by Vanyashin and Terent'ev~\cite{Vanyashin:1965ple}. They studied a non-renormalisable model in which the photon coupled to a pair of massive charged vector bosons, whose masses were put in by hand, and found that one-loop vacuum polarisation effects caused the effective electric charge to decrease with increasing energy - see their equation (32). This prophetic paper went largely unnoticed.
Then, in 1969 Khriplovich made a complete calculation of the one-loop charge renormalisation in a non-Abelian SU(2) gauge theory, showing that it was asymptotically free~\cite{Khriplovich:1969aa}. However, his paper also did not attract much attention.

The situation started changing at a conference on gauge theories in Marseilles in 1972. Georgio Parisi emphasised the necessity of asymptotic freedom for describing deep-inelastic scattering~\cite{Parisi:1973ma}, and Symanzik gave a talk in which he observed that $\phi^4$ theory would be asymptotically free if the quartic self-coupling were negative~\cite{Symanzik:1973hx,Marseille}. In the discussion at the end of Symanzik's talk, 't Hooft remarked that he had calculated the one-loop charge renormalisation in non-Abelian gauge theory, and found that it was negative. However, he did not emphasise the physical importance of this observation, and it seems not to have generated much excitement in the audience.

In view of the necessity of asymptotic freedom to describe the (near) scaling observed in deep-inelastic scattering, the ultraviolet behaviour of many field theories was investigated, with discouraging results~\cite{Coleman:1973sx}. However, the breakthrough came in 1973 when asymptotic freedom in non-Abelian gauge theories was rediscovered and the connection to deep-inelastic scattering was made in foundational papers by Politzer~\cite{Politzer:1973fx} and by Gross and Wilczek~\cite{Gross:1973id}, leading them to proclaim that they had found the theory of the strong interactions. Specifically, it was the non-Abelian SU(3) gauge theory of colour, subsequently christened Quantum Chromodynamics (QCD).

Many were intrigued in the summer of 1974 by the announcement of early results from a deep-inelastic muon scattering experiment at Fermilab that exhibited qualitative consistency with expectations from QCD~\cite{Fox:1974ry}. At the same time there was surprise when CEA measured an increase in $R$ to well above the predicted quark-parton value $R \simeq 2$ at centre-of-mass energies at 4 and 5~GeV~\cite{LitkeCEA1973,TarnopolskyCEA1974}, a trend supported by initial measurements at SPEAR. These results even triggered some speculations that $e^+ e^-$ collisions at these energies might be exhibiting some form of diffractive behaviour~\cite{Nanopoulos:1974am}, with a near-constant hadronic cross-section. 

This puzzle was resolved in late 1974 when SPEAR measurements revealed resonance structures in $e^+ e^-$ annihilation between 3 and 4~GeV~\cite{psi,psiprime}, which were  identified as charmonium~\cite{Appelquist:1974zd}, and later confirmed $R \sim 4$ at energies $\gtrsim 4$~GeV due to the production of charmed particles. These observations rekindled faith in the quark-parton model as justified by QCD.

\section{The Proposal to Search for 3-Jet Events}

This was the context for a discussion I had in the CERN cafeteria in late 1975. Although theorists were sure of the reality of gluons, which was indicated indirectly by measurements of the distributions of quarks in the proton as well as deep-inelastic scaling violations, there was no direct evidence for their existence.

Moreover, although statistical evidence had been found for two-jet events in low-energy electron-positron annihilation into hadrons at SPEAR at SLAC, large transverse-momentum jets had not yet been observed at the ISR proton-proton collider at CERN. It was known that the transverse-momentum spectrum of individual hadron production had a tail above the exponential fall-off seen in earlier experiments, but the shape of the spectrum did not agree with naïve predictions based on the hard scattering of quarks and gluons~\cite{Cahalan:1974tp}, and rival theories – such as the constituent-interchange model - were being touted.

\begin{figure}[htb]
\begin{center}
%%%%%%%%%%%%%%%%%%%%%%%%%%%%%%%
\resizebox{9cm}{!}{\includegraphics{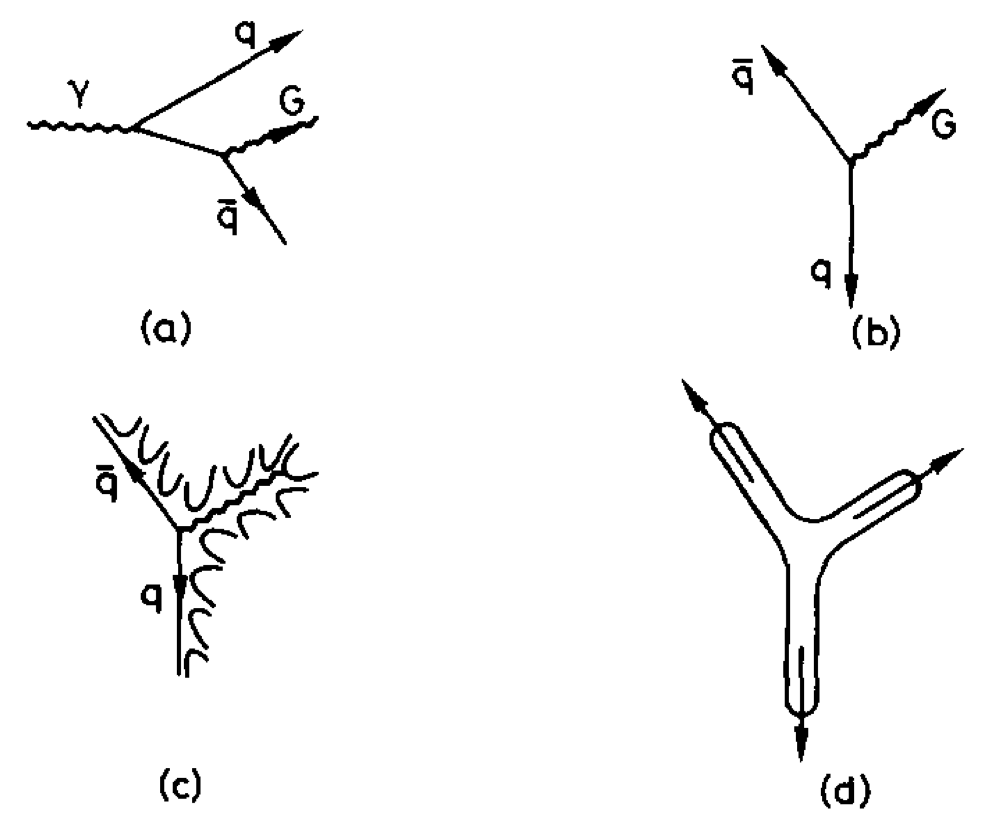}}
\end{center}
%\vspace{-3cm}
\caption{\it (a) The graph for hard gluon bremsstrahlung; (b) in momentum space; (c) metamorphosis
into hadrons, and (d) the momentum space structure of the final state~\cite{Ellis:1976uc}.}
\label{fig:3jet}
\end{figure}

On my way back from the CERN cafeteria, as I was walking over the bridge back towards my office and turned the corner by the library, it occurred to me that the simplest experimental situation to search directly for the gluon would be through production via hard gluon bremsstrahlung in electron-positron annihilation: $e^+ e^- \to q \bar q g$, which could produce three-jet final states (see Fig.~\ref{fig:3jet}). In the clean experimental environment of $e^+ e^-$ collisions without pesky hadronic backgrounds, such events should be easy to see.

Two higher-energy collider projects were then in preparation, PETRA at DESY and PEP at SLAC, and the fact that two-jet events had been seen at SPEAR at energies $\lesssim 7$~GeV made me think that these new colliders should have sufficient energy to observe clear-cut three-jet events. 

My theoretical friends Graham Ross, Mary Gaillard and I then calculated the gluon bremsstrahlung process in QCD~\cite{Ellis:1976uc}, finding the following kinematic distribution:
\begin{equation}
    \frac{1}{\sigma_{\rm tot}} \frac{{\rm d^2} \sigma (q \bar q g)}{{\rm d} x_1 {\rm d} x_2} \; \simeq \frac{2 \alpha_s(Q^2)}{3 \pi} \frac{x_1^2 + x_2^2}{(1-x_1)((1-x_2)} \, ,
    \label{3vector}
\end{equation}
where $x_1$ and $x_2$ are the fractions of the $e^\pm$ beam energies carried by the quark and antiquark.
We argued that at lower energies this process would first manifest itself via jet broadening in a coplanar event, which we estimated phenomenologically using the sphericity variable, and that three-jet events would appear clearly at higher energy, featuring the long-sought ‘smoking gluon’. As we wrote: {\it ``Motivated by the approximate validity of the naive parton model and by asymptotic freedom, we suggest that hard gluon bremsstrahlung may be the dominant source of hadrons with large momenta transverse to the main jet
axis. This process should give rise to three-jet final states”}. We acknowledged in our paper the appearance of infrared and collinear singularities in the kinematic distribution (\ref{3vector}), familiar from studies of soft bremsstrahlung in QED, but argued that these singularities would not affect the observability of three jets when the bremssstrahlung was sufficiently hard.

For comparison, we also contrasted the predictions of QCD with those of a hypothetical theory based on scalar gluons $S$:

\begin{equation}
    \frac{1}{\sigma_{\rm tot}} \frac{{\rm d^2} \sigma (q \bar q S) }{{\rm d} x_2 {\rm d} x_2} \; \simeq \frac{2 \alpha_s(Q^2)}{3 \pi} \frac{x_3^2}{(1-x_1)((1-x_2)} \, ,
    \label{3scalar}
\end{equation}
where $x_3$ is the fraction of the $e^\pm$ beam energy carried by the scalar gluon. The kinematic distributions (\ref{3vector}) and (\ref{3scalar}) are quite different, offering the prospect of measuring the spin of the gluon, as discussed below.

I was already in contact with experimentalists at DESY, particularly my friend Bj{\o}rn Wiik, one of the leaders of the TASSO Collaboration at PETRA, and quickly got him enthusiastic about the three-jet idea. Soon after Mary Gaillard, Graham Ross and I issued our preprint, I made a visit to DESY and gave a seminar about it. The reception by DESY theorists was skeptical, even hostile in some cases, with fierce questioning why the short-distance structure of QCD should survive the hadronization process. My reply was that hadronization was expected to be a soft process involving small exchanges of momenta, and that statistical evidence for two-jet events exhibiting this behaviour had already been found at SPEAR. At the suggestion of Bjorn Wiik, I also went to the office of his colleague in the TASSO Collaboration that was preparing to take data at PETRA, its spokesperson G\"unter Wolf, to present the three-jet idea. He listened much more politely than the theorists and recorded it in his experimental notebook.

\section{Subsequent Theoretical Developments}

The second paper on three-jet events was published in 1977 by Tom DeGrand, Jack Ng and Henry Tye~\cite{DeGrand:1977sy}, who recalculated the QCD prediction, correcting a numerical error in our original calculation, and contrasted it with the prediction of a string model. 

Next up, also in 1977, George Sterman and Steve Weinberg~\cite{Sterman:1977wj} published a very influential paper showing how jet cross sections could be defined rigorously in QCD with a careful treatment of infrared and collinear singularities. In our 1976 paper, we had discussed these singularities, but had contented ourselves with showing that they were unimportant in the three-jet kinematic region of interest to us. Sterman and Weinberg opened the way to a systematic study of well-defined variables for describing jet broadening and multi-jet events such as thrust.~\footnote{The original sphericity variable proposed by Bjorken and Brodsky that we used to estimate jet broadening in our paper was not infrared safe, but this was not important for the observation of three-jet events.} 

\begin{figure}[htb]
\begin{center}
%%%%%%%%%%%%%%%%%%%%%%%%%%%%%%%
\resizebox{9cm}{!}{\includegraphics{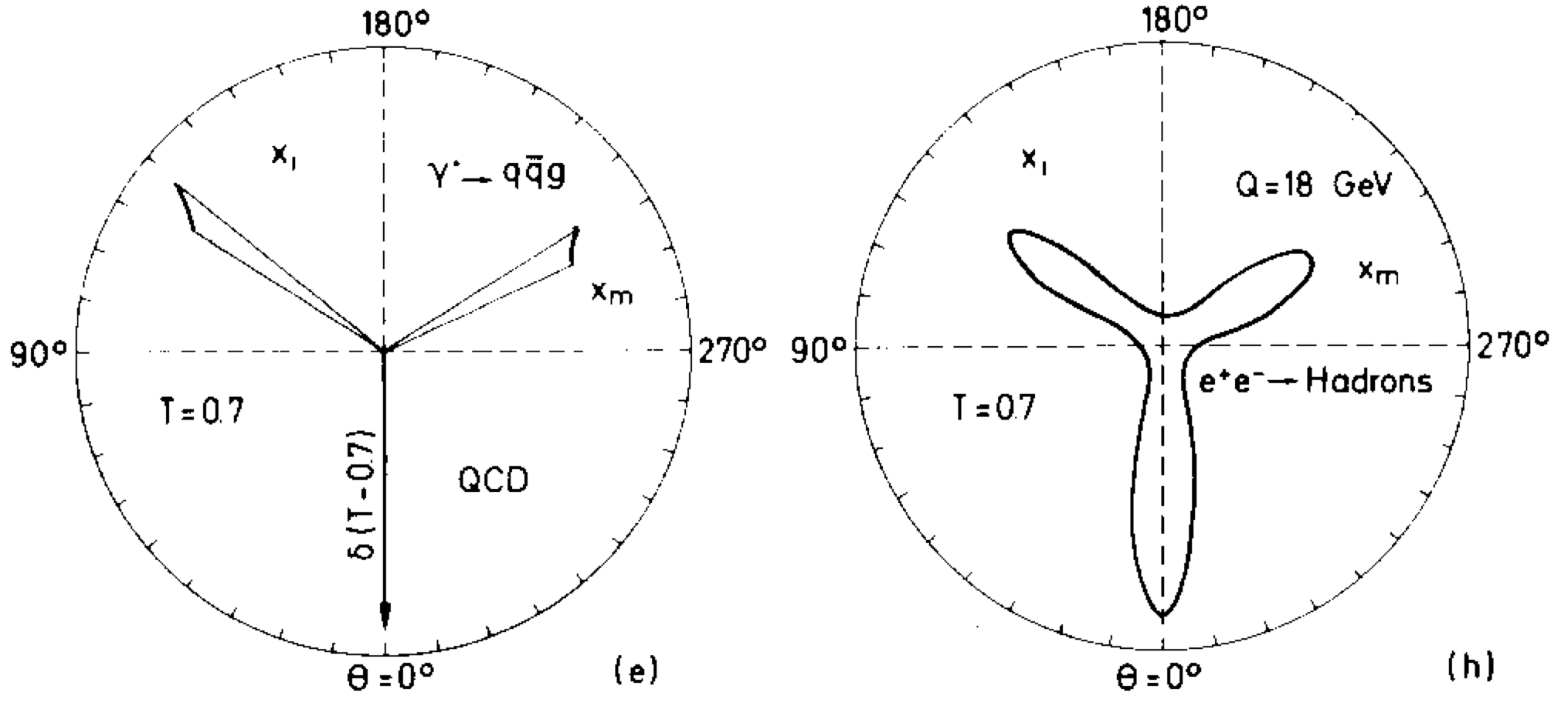}}
\end{center}
%\vspace{-3cm}
\caption{\it An example (left) of a simulated antenna pattern calculated for a superposed sample of events with thrust $T \simeq 0.7$, displaying after hadronisation (right) an iconic ``Mercedes star"~\cite{DeRujula:1978vmq}.}
\label{fig:Mercedes}
\end{figure}

In 1978 Alvaro De R\'ujula, Emmanuel Floratos, Mary Gaillard and I wrote a paper proposing the measurement of ‘antenna patterns’ superposing the angular distributions of energy deposition in samples of events~\cite{DeRujula:1978vmq}. These could be calculated reliably in QCD and used in principle to extract statistical evidence for gluon radiation, even if individual three-jet events could not be distinguished. Fig.~\ref{fig:Mercedes} shows an example of a antenna pattern we calculated for a superposed sample of events displaying an iconic ``Mercedes star".

\section{Experimental Discovery}

Following a suggestion by Klaus Koller and Tom Walsh~\cite{Koller:1977at}, in 1978 the PLUTO Collaboration reported a first study of hadronic final states in $\Upsilon$ decay measured at DESY's DORIS $e^+e^-$ collider, looking for evidence that it decayed primarily to three gluons, as predicted by QCD. They found that the hadronic final states were different from those off resonance, and had kinematic distributions consistent with three-gluon predictions. However, the centre-of-mass energy was too low for a distinct three-jet structure to become  evident~\cite{PLUTO:1978jrw}.

In the mean time, the PETRA collider had been proposed in 1974, with no mention of gluons. Nor were they mentioned in a Discussion Meeting on PETRA physics held in March 1976, the month before our paper appeared~\cite{Soding:2010zz}. By 1978 preparations for high-energy data-taking with its four detectors, TASSO, JADE, PLUTO and MARK-J were in full swing. I maintained regular contacts with Bj{\o}rn Wiik, as he came frequently to CERN around that time for various committee meetings, and I was working with him to advocate the physics of electron-proton colliders. He told me that Sau Lan Wu had joined TASSO, and asked me whether I thought it would a good idea if she prepared a three-jet analysis for the collaboration, to which I agreed readily. In April 1979 she and Georg Zobernig published a paper~\cite{Wu:1979iz} proposing an algorithm for distinguishing three-jet events.

\begin{figure}[htb]
\begin{center}
%%%%%%%%%%%%%%%%%%%%%%%%%%%%%%%
\resizebox{9cm}{!}{\includegraphics{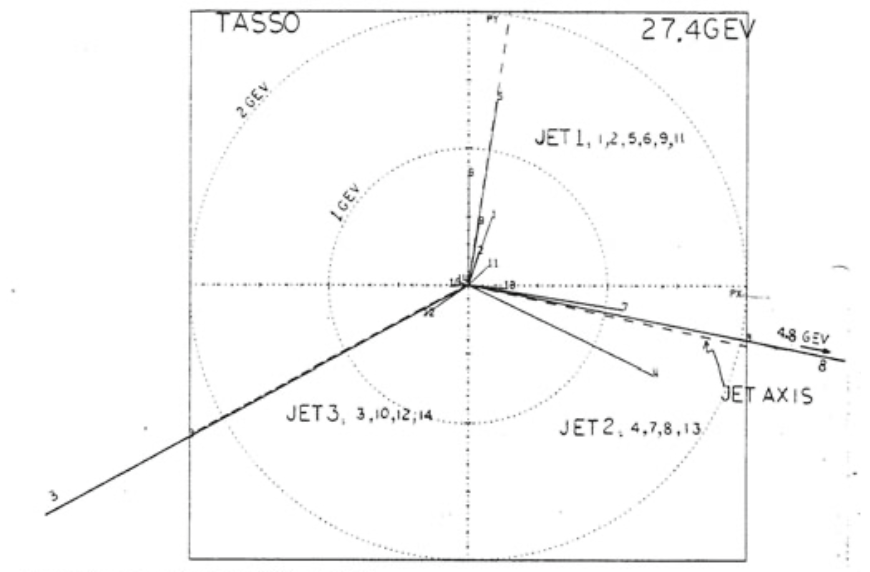}}
\end{center}
%\vspace{-3cm}
\caption{\it The first three-jet event found by the TASSO Collaboration at a centre-of-mass energy of 27.4~GeV, presented by Bj{\o}rn Wiik at the Bergen neutrino conference in June 1979~\cite{BergenWiik}.}
\label{fig:First3}
\end{figure}

During the second half of 1978 and the first half of 1979 the collision energy of PETRA was being increased systematically. The first three-jet news came in June 1979 at the time of a neutrino conference in Bergen, Norway. The weekend before the meeting, I was staying with Bj{\o}rn Wiik at his father’s house beside a fjord when Sau Lan Wu arrived over the hills, bearing printouts of the first three-jet event, shown in Fig.~\ref{fig:First3}. Bj{\o}rn Wiik included the event in his talk at the conference~\cite{BergenWiik}, and I also mentioned it in mine~\cite{BergenEllis}. I remember Don Perkins asking whether one event was enough to prove the existence of the gluon: my touch-in-cheek response was that it was difficult to believe in eight gluons on the strength of a single event!

The next outing for three-jet events was the EPS conference in Geneva in July. Three members of the TASSO collaboration, Roger Cashmore, Paul S\"oding and G\"unter Wolf, spoke at the meeting and presented several clear three-jet events~\cite{EPS}. Gluons were looking good!

The official announcement of the gluon discovery came at the Lepton-Photon Symposium held at Fermilab in August 1979. All four PETRA experiments showed evidence: TASSO, JADE and PLUTO presented evidence for jet broadening and striking three-jet events, while the MARK-J Collaboration presented a statistical analysis of antenna patterns~\cite{FNAL}, and I gave a theoretical review~\cite{EllisFNAL}. One three-jet event was presented at a press conference, and a journalist asked which jet was the gluon. He was told that the smart money was on the one on the right (or was it the left?). Reviewing $e^+ e^-$ results at the Lepton-Photon Symposium, Haim Harari concluded: {\it ``It has been clear for some time that the most direct way of ``discovering" the gluon would be to observe ``gluon jets"... Have we really seen three-jet events in $e^+ e^-$ collisions? If we did, does that confirm the existence of the gluon? Our answer to both questions is a cautious, qualified yes..."}~\cite{Harari}. 

Refereed publications by the four PETRA collaborations soon appeared~\cite{TASSO3jet,MarkJ3jet,PLUTO3jet,JADE3jet}, and the gluon finally joined the Pantheon of established particles as the first gauge boson after the photon to be discovered.

\begin{figure}[htb]
\begin{center}
%%%%%%%%%%%%%%%%%%%%%%%%%%%%%%%
\resizebox{9cm}{!}{\includegraphics{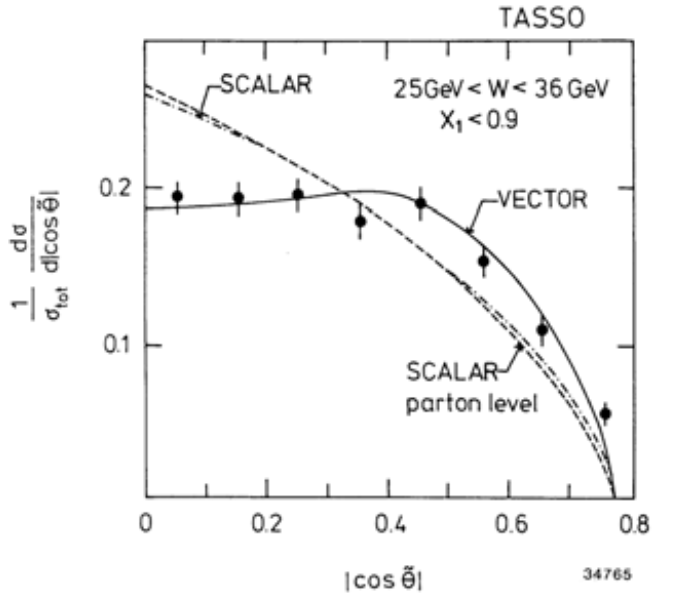}}
\end{center}
%\vspace{-3cm}
\caption{\it A three-jet angular distribution measured by the TASSO Collaboration, which shows that the vector-gluon hypothesis is strongly favoured~\cite{TASSO:1980lqw}.}
\label{fig:gluonspin}
\end{figure}

An important question remained: was the gluon a vector particle as predicted by QCD, or was it a scalar boson? In 1978 Inga Karliner and I had written a paper~\cite{Ellis:1978wp} suggesting how to use angular distributions in three-jet events to distinguish the two possibilities, based on our intuition about the nature of gluon bremsstrahlung. This was used in 1980 by the TASSO collaboration to show that the gluon was indeed a vector particle~\cite{TASSO:1980lqw}, as seen in Fig.~\ref{fig:gluonspin}, a result confirmed by the other PETRA experiments in various ways.

\section{Next Theoretical Steps}

Gluon jet studies developed subsequently into a precision technique for testing QCD. One-loop NLO corrections to three-jet cross sections were calculated by Keith Ellis, Douglas Ross and Tony Terrano~\cite{Ellis:1980nc} and used, particularly by the LEP collaborations, to measure the strong coupling and its running with energy. The latter also used four-jet events to verify the QCD predictions for the three-gluon coupling, a crucial consequence of the non-Abelian nature of QCD.

Then, in 2007 the two-loop NNLO corrections to three-jet production and related event shape observables were calculated by Aude Gehrmann-De Ridder, Thomas Gehrmann, Nigel Glover and Gudrun Heinrich~\cite{Gehrmann-DeRidder:2007foh}, making possible even higher precision studies of QCD in three- and four-jet final states in $e^+ e^-$ annihilation~\cite{PDG}.

\section{Afterword}

It may be difficult for recent generations of particle physicists to imagine a time when the gluon was not known to be a physical particle. Many theorists were convinced of its reality after the proposal of asymptotically free QCD as the theory of the strong interactions. Nevertheless, experimental proof of its existence was mandatory. I have described in this paper my point of view how this proof came about - see~\cite{Soding:2010zz} for an experimental perspective. For a review of subsequent theoretical developments in precision pertubative QCD calculations, see~\cite{Ellis:2026nbw}.

\section*{Acknowledgements}

I thank Sebastian Ellis and Heniek Kowalski for their useful comments on this paper.

\end{document}